\documentclass[%
 aip,
 amsmath,amssymb,
 reprint,%
]{revtex4-1}

\usepackage{graphicx}
\usepackage{dcolumn}
\usepackage{bm}

\usepackage[utf8]{inputenc}
\usepackage[T1]{fontenc}
\usepackage{mathptmx}
\usepackage{etoolbox}
\usepackage{array}
\usepackage{chemformula}
\usepackage{siunitx}
\usepackage{gensymb}
\usepackage{tabularx}

\newcommand{\Er}{\ch{Er^{3+}}}

\makeatletter
\def\@email#1#2{%
 \endgroup
 \patchcmd{\titleblock@produce}
  {\frontmatter@RRAPformat}
  {\frontmatter@RRAPformat{\produce@RRAP{*#1\href{mailto:#2}{#2}}}\frontmatter@RRAPformat}
  {}{}
}%
\makeatother
\begin{document}

\preprint{AIP/123-QED}

\title[Heteroepitaxial integration of erbium-doped calcium tungstate thin films on (001)-oriented silicon]{Heteroepitaxial integration of erbium-doped calcium tungstate thin films on (001)-oriented silicon}

\author{Ignas Masiulionis}
\affiliation{Pritzker School of Molecular Engineering, University of Chicago, Chicago, Illinois 60637, United States.}
\affiliation{Materials Science Division, Argonne National Laboratory, Lemont, Illinois 60439, United States.}
\author{Bonnie Y.X. Lin}
\affiliation{Department of Materials Science and Engineering, Massachusetts Institute of Technology, Cambridge, Massachusetts 02139, United States.}
\author{Yizhi Zhao}
\affiliation{Pritzker School of Molecular Engineering, University of Chicago, Chicago, Illinois 60637, United States.}
\affiliation{Materials Science Division, Argonne National Laboratory, Lemont, Illinois 60439, United States.}
\author{Debaleen Biswas}
\affiliation{Pritzker School of Molecular Engineering, University of Chicago, Chicago, Illinois 60637, United States.}
\affiliation{Materials Science Division, Argonne National Laboratory, Lemont, Illinois 60439, United States.}
\author{Claire McDermott}
\affiliation{Pritzker School of Molecular Engineering, University of Chicago, Chicago, Illinois 60637, United States.}
\affiliation{Materials Science Division, Argonne National Laboratory, Lemont, Illinois 60439, United States.}
\author{Jialun Ge}
\affiliation{Pritzker School of Molecular Engineering, University of Chicago, Chicago, Illinois 60637, United States.}
\affiliation{Materials Science Division, Argonne National Laboratory, Lemont, Illinois 60439, United States.}
\author{Gregory D. Grant}
\affiliation{Pritzker School of Molecular Engineering, University of Chicago, Chicago, Illinois 60637, United States.}
\affiliation{Materials Science Division, Argonne National Laboratory, Lemont, Illinois 60439, United States.}
\author{Jiefei Zhang}
\affiliation{Materials Science Division, Argonne National Laboratory, Lemont, Illinois 60439, United States.}
\affiliation{Center for Molecular Engineering, Argonne National Laboratory, Lemont, IL, 60439, United States.}
\author{James M. LeBeau}
\affiliation{Department of Materials Science and Engineering, Massachusetts Institute of Technology, Cambridge, Massachusetts 02139, United States.}
\author{David D. Awschalom}
\affiliation{Pritzker School of Molecular Engineering, University of Chicago, Chicago, Illinois 60637, United States.}
\affiliation{Materials Science Division, Argonne National Laboratory, Lemont, Illinois 60439, United States.}
\affiliation{Department of Physics, University of Chicago, Chicago, Illinois 60637, United States.}
\affiliation{Center for Molecular Engineering, Argonne National Laboratory, Lemont, IL, 60439, United States.}
\author{Supratik Guha}
 \email{guha@uchicago.edu.}
\affiliation{Pritzker School of Molecular Engineering, University of Chicago, Chicago, Illinois 60637, United States.}
\affiliation{Materials Science Division, Argonne National Laboratory, Lemont, Illinois 60439, United States.}
\affiliation{Center for Molecular Engineering, Argonne National Laboratory, Lemont, IL, 60439, United States.}

\date{\today}

\begin{abstract}

Heteroepitaxial oxide integration on silicon (001) substrates enables scalability while employing already-existing fabrication techniques. However, most oxides are thermodynamically unstable on silicon, complicating direct epitaxial growth. In this study, we have deposited calcium tungstate \ch{CaWO4} thin films doped with 30 ppm erbium using molecular beam epitaxy (MBE) on three different substrates -- yttria stabilized zirconia (YSZ) (001), silicon (001), and silicon-on-insulator (SOI) (001) with 15 nm of epitaxially deposited YSZ. We are able to demonstrate heteroepitaxial integration of \ch{CaWO4} on silicon (001) by employing a thin epitaxial YSZ buffer layer. X-ray and electron microscopy studies are used to confirm the appropriate epitaxial registry as well as to identify crystalline structure of the deposited thin film. We find that different strain profiles identified by the x-ray studies lead to shifts in erbium $Y_1-Z_1$ emission line as evident from the optical study. 

\end{abstract}

\maketitle

\section{\label{sec:level1}Introduction}

Calcium tungstate (\ch{CaWO4}) has recently received significant attention as an host for trivalent erbium (\Er{}) spin qubits.\cite{phenicie2019, xie2021, rancic2022, ourari2023, horvath2023, gerasimov2024, hartman2026}. The recent demonstration of indistinguishable single photon emission\cite{ourari2023} and long spin coherence lifetime of 23 ms in bulk \ch{CaWO4}\cite{le2021} (in good agreement with theoretically calculated values\cite{kanai2022}) satisfy some of the key requirements for quantum repeaters. However, the capacity to epitaxially integrate host material onto silicon (001) substrates is particularly important for practical applications, as a large variety of electronics and photonics are based on this platform, and provide a pathway toward scalable integration with already-established infrastructure. 

Thin film deposition of calcium tungstate \ch{CaWO4} has been demonstrated in the literature.~\cite{tang2024, tang2026, seth2026} However, growth of epitaxial \ch{CaWO4} thin films on Si(001) has remained elusive, despite a modest lattice mismatch ($\sim$ 3.5\%). In general, epitaxial integration of oxides directly on industry standard silicon (001) can be challenging, due to interfacial oxidation or due to the thermodynamic instability of many oxides on a silicon surface.~\cite{hubbard1996} Indeed, though numerous studies have investigated various \Er{}-doped thin film oxides,~\cite{singh2020, dibos2022, ji2024, grant2024, tang2024, masiulionis2025, tang2026, seth2026} none of these demonstrate epitaxial growth on (001)-oriented silicon.  Epitaxial oxide integration on silicon (001) has been achieved for perovskites, such as \ch{SrTiO3} and \ch{BaTiO3}, by exploiting lattice-matched alkali-earth metal-oxide interfacial layers~\cite{mckee1991,yu2000} or YSZ (yttria-stabilized zirconia) buffer layers.~\cite{fukumoto1988,bardal1994,wang2000,bachelet2011,dubbink2017}

In this work, we show (using molecular beam epitaxy, MBE) the successful heteroepitaxial integration of \ch{CaWO4} on Si (001) by employing a thin epitaxial YSZ buffer layer. We report a detailed material property study of the epitaxial films using x-ray diffraction (XRD) and electron microscopy (STEM and SEM) techniques. We also carry out a detailed study of \Er{}-doped epitaxial \ch{CaWO4} on Si (001) thin films using time-resolved photoluminescence excitation (PLE), observing strain-related $Y_1-Z_1$ emission line shifts. Furthermore, after performing a 1000 \celsius{} anneal in \ch{Ar}/\ch{O2} atmosphere for one hour, we observe inhomogeneous linewidth narrowing of up to 25\% (15.3 GHz in \ch{CaWO4} grown on YSZ buffered Si (001) case), optical relaxation time ($T_1$) increase of up to 58\% (5.2 ms in \ch{CaWO4} grown on directly on Si (001) case), and reduction in \ch{CaWO4} (004) XRD peak linewidth of up to 18\% (495 arcseconds in \ch{CaWO4} grown on YSZ buffered Si (001) case). This work shows that \Er{}-doped epitaxial \ch{CaWO4} on Si (001) is a promising scalable platform for \Er{}-based quantum technology. 

\section{Methods}

\begin{figure*}[t]
    \centering
    \includegraphics[width=0.9\textwidth]{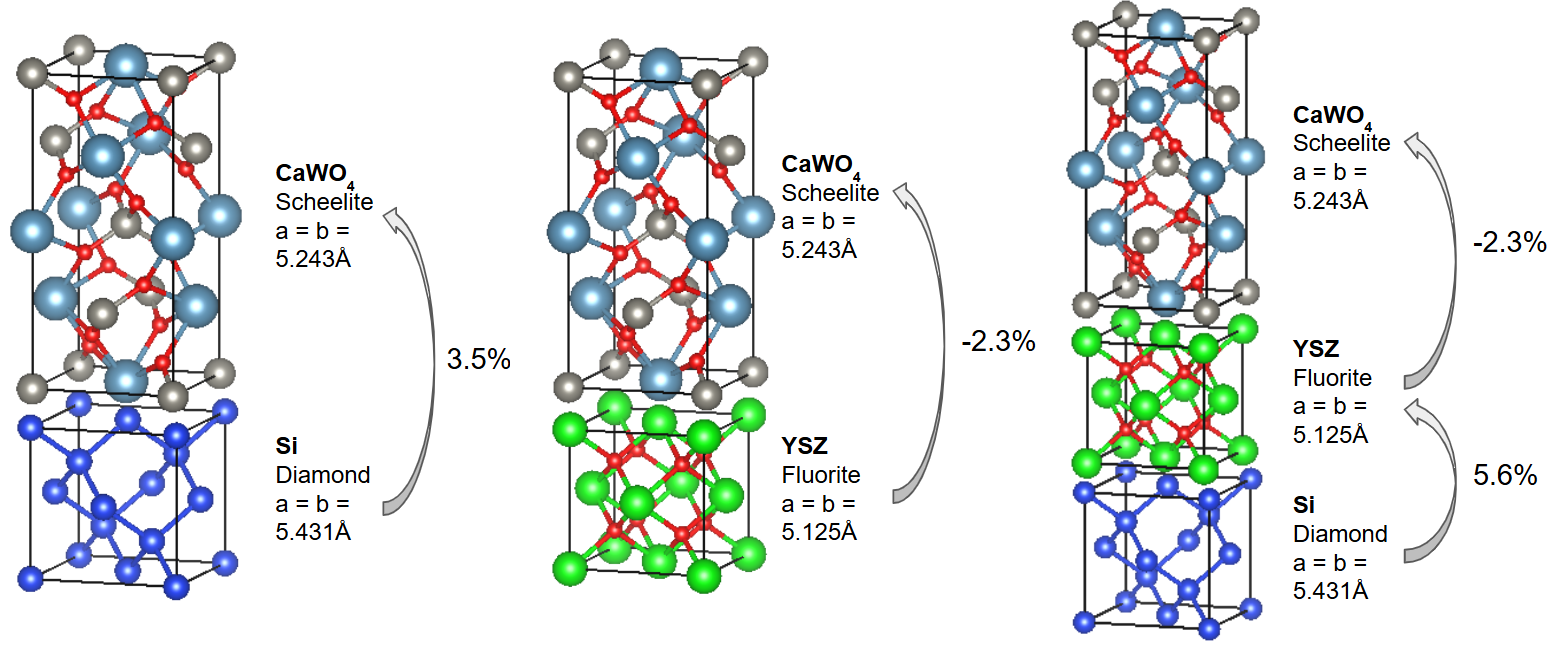}
    \caption{Supercell structures (rendered in \textsc{Vesta}~\cite{Momma2011}) of the various material stacks used in the study, with in-plane lattice constants and lattice mismatches at room temperature between consecutive layers.}
    \label{supercell}
    \noindent\rule{\textwidth}{1pt}
\end{figure*}

\subsection{Substrate preparation and thin film growth}

Films are grown using a RIBER CZ21 MBE Cluster tool described elsewhere. \cite{masiulionis2025} The depositions in this study are performed on silicon (001), silicon-on-insulator (SOI) (001), and bulk YSZ (001) substrates. Prior to introduction to the growth chamber, substrates are chemically treated \textit{ex situ} with either a modified HF-last RCA cleaning process~\cite{reinhardt2018} (for silicon substrates), or acetone and isopropanol cleaning (for YSZ substrates). Substrates are then loaded into the MBE and degassed \textit{in situ} in a dedicated chamber before being transferred to the growth chamber. YSZ additionally undergoes \textit{in situ} RF oxygen plasma cleaning within the growth chamber prior to thin film deposition. More detailed sample cleaning and preparation information can be found elsewhere.~\cite{masiulionis2025}

YSZ is deposited on either silicon or SOI(001) substrates using a Telemark 575 linear three-pocket electron-beam evaporator mounted at the bottom of the growth chamber, operated at an accelerating voltage of 7 kV and an emission current of 150 mA. Millimeter-size 8\% mol cylindrical YSZ pellets (99.99\% purity) are loaded into a 15 cc graphite crucible and used as source material for this study. Growth rates from 2 to 40 nm/hr and films of 5 to 20 nm thickness are investigated during growth optimization. The substrate temperatures during YSZ deposition are between 600 and 875 \celsius{}, as measured by pyrometer. Based on RHEED observations, no differences in growth quality are observed between silicon and SOI substrates.

For \ch{CaWO4} deposition, calcium pellets (\ch{Ca}) and tungsten trioxide powder (\ch{WO3}) are loaded into effusion cells and thermally evaporated. An RF oxygen plasma beam is used to provide additional oxygen to the growth. The deposition process for \ch{CaWO4} is similar to that reported by us previously for MBE deposition of the closely related material~\ch{CaMoO4}.\cite{masiulionis2025} Substrate temperatures during depositions are between 600 to 800 \celsius{} as measured by pyrometer, and \ch{WO3}/\ch{Ca} ratios from 0.9 to 3.2 are explored with a total incident \ch{Ca} plus \ch{WO3} flux of 1e-7 to 5e-7 torr beam equivalent pressure (BEP). Oxygen is introduced at a flow rate of 3.0 sccm ($\sim$2.5e-5 torr chamber partial pressure) with RF power set to 425 watts during the deposition.

The deposition of YSZ on SOI (001) substrate is carried out at 600 \celsius{}, targeting a 15 nm thick layer. YSZ films are annealed post-deposition \textit{ex situ} at atmospheric pressure in a tube furnace under 50 sccm flow of \ch{Ar/O2} at 1000 \celsius{} for one hour, after which the sample is loaded back into the MBE for subsequent growth of \ch{CaWO4}.  This annealing configuration is selected for YSZ thin films based on \textit{in situ} annealing experiments (see Supplemental Information, SI).

\ch{CaWO4} films are also annealed post-deposition under the same conditions.  This annealing configuration is selected for \ch{CaWO4} optimization based prior success in eliminating molybdenum suboxide phases in similar films,\cite{masiulionis2025} and the chemical similarities between tungsten and molybdenum suboxides. All \textit{ex situ} anneals in this study are performed at the stated condition unless otherwise indicated.

Thin films in this study are \textit{in situ} monitored during deposition using reflective high energy electron diffraction (RHEED) with an electron beam accelerated at 15 keV. 

\begin{figure*}[htpb]
    \noindent\rule{\textwidth}{1pt}
    \centering
    \includegraphics[width=0.9\textwidth]{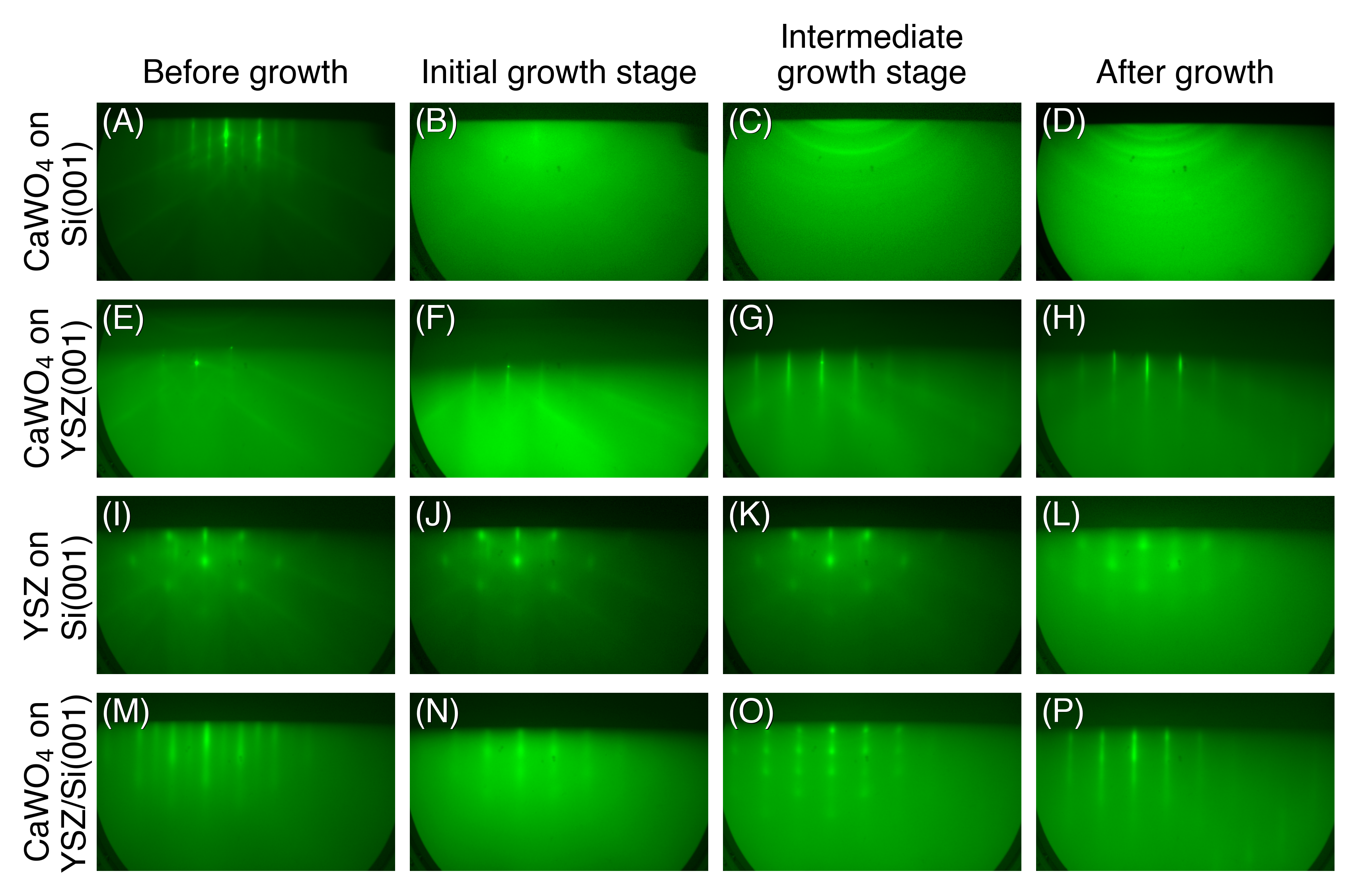}
    \caption{RHEED evolution images during \ch{CaWO4} growth along the $\langle110\rangle$ azimuth of various substrates. (A)-(D) \ch{CaWO4} growth directly on silicon (001) substrate. (E)-(H) \ch{CaWO4} growth directly on YSZ (001) substrate. (I)-(L) YSZ buffer growth on SOI (001) substrate. (M)-(P) \ch{CaWO4} growth on YSZ buffered SOI (001).}
    \label{RHEED}
    \noindent\rule{\textwidth}{1pt}
\end{figure*}

\begin{figure*}[htpb]
    \centering
    \includegraphics[width=0.9\textwidth]{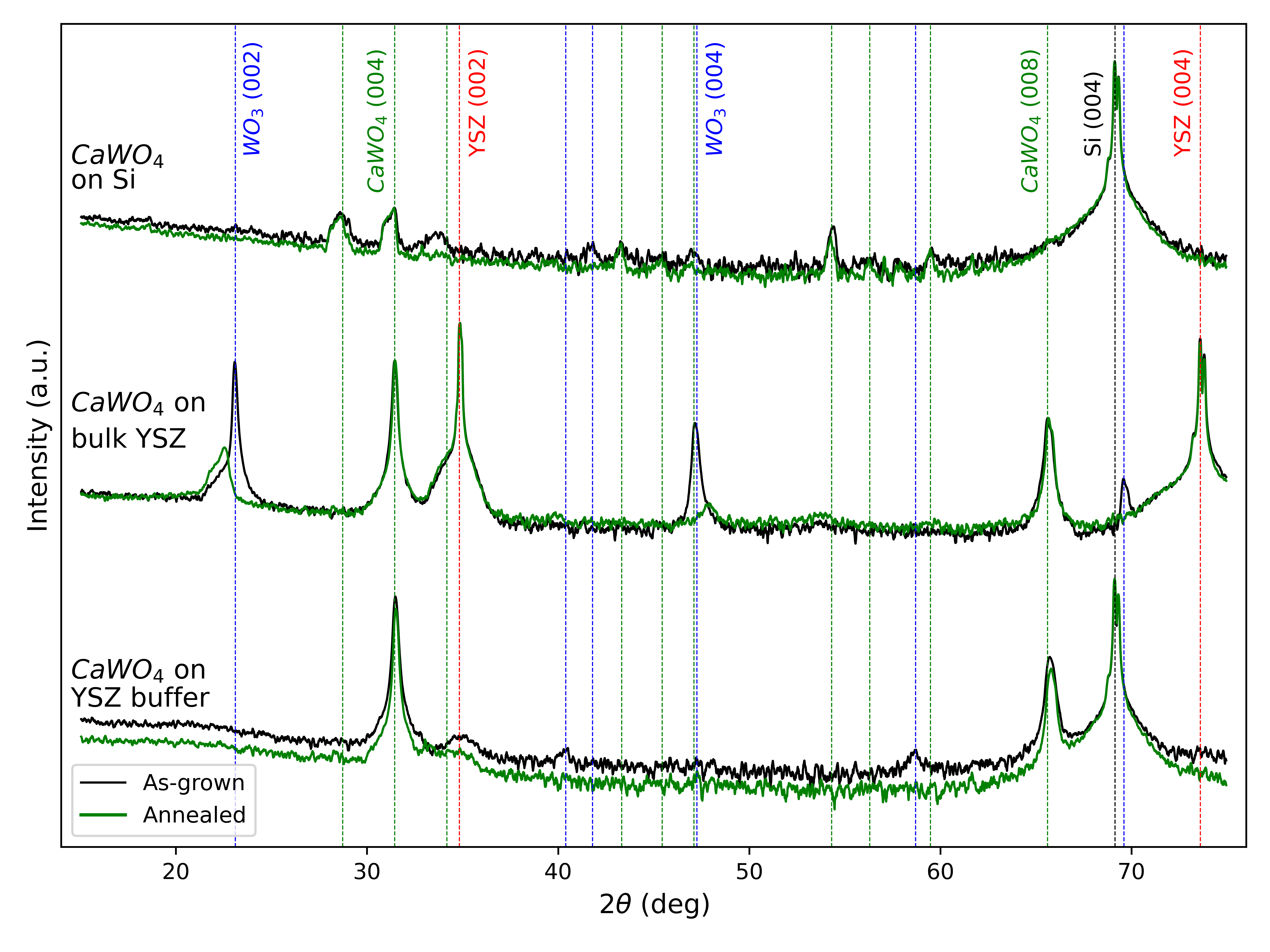}
    \caption{XRD scans of three different pairs of as-grown and annealed \ch{CaWO4} thin films grown on three different substrates. The plot includes scans of as-grown films (in black) and scans of a film annealed at 1000 \celsius{} for 1 hour at atmospheric pressure in 20\% oxygen balanced with argon (in green). Vertical dashed lines indicate Bragg conditions for various crystalline phases -- \ch{CaWO4} in green, \ch{WO3} in blue, \ch{YSZ} in red, and \ch{Si} in black. The reflections of interest are additionally labeled with their Miller indices.}
    \label{1DXRD}
    \noindent\rule{\textwidth}{1pt}
\end{figure*}

\begin{figure}[htpb]
    \centering
    \includegraphics[width=0.45\textwidth]{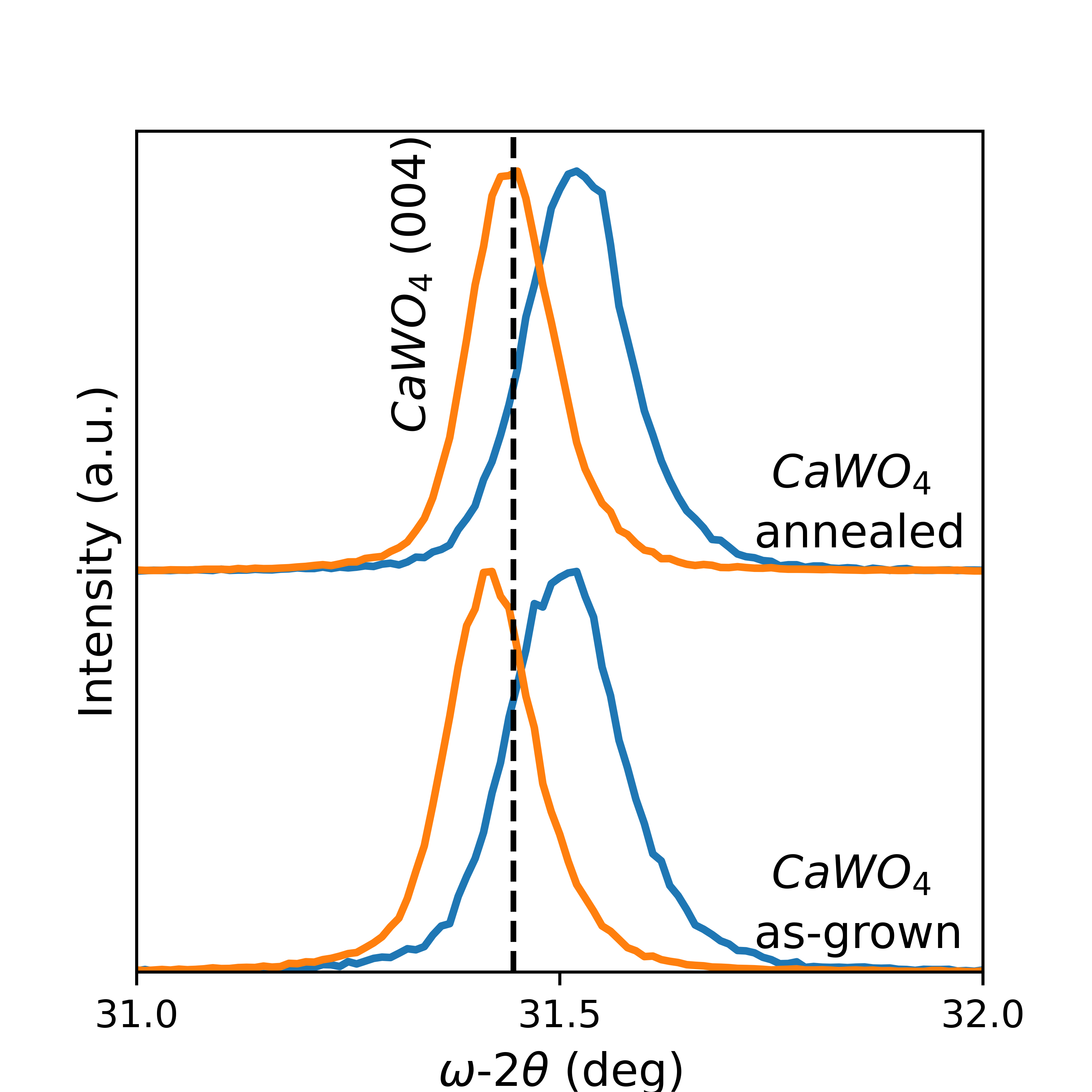}
    \caption{HRXRD scans of two different pairs of as-grown and annealed \ch{CaWO4} thin films grown on bulk YSZ and SOI with 15nm YSZ buffer. The plot includes scans of films grown on buffered YSZ (in blue) and scans of a film grown on bulk YSZ (in orange). The anneals were performed at 1000 \celsius{} for 1 hour at atmospheric pressure in 20\% oxygen balanced with argon. Vertical dashed black line indicate Bragg condition for \ch{CaWO4} (004) reflection.}
    \label{HRXRD}
    \noindent\rule{0.48\textwidth}{1pt}
\end{figure}

\subsection{Structural and optical characterization}

\begin{figure}[t]
    \centering
    \includegraphics[width=0.45\textwidth]{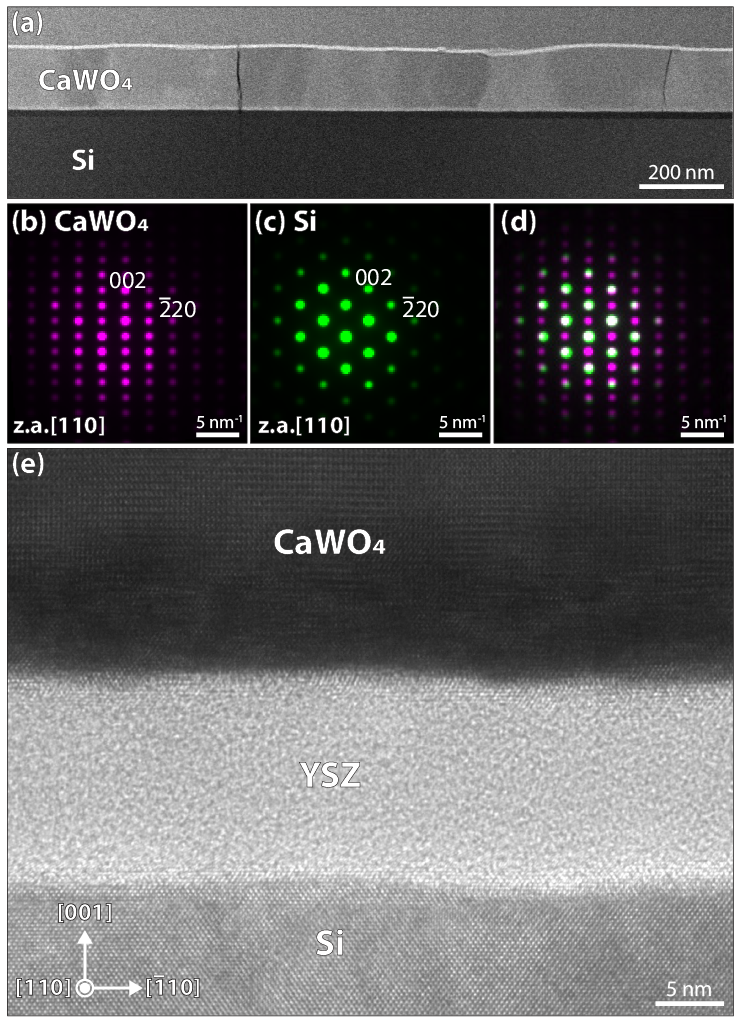}
    \caption{(a) STEM-LAADF image of heteroepitaxially grown \ch{CaWO4} on YSZ buffered silicon after 1000 \celsius{} 1 hour \ch{O2/Ar} anneal. (b-d) 
    NBED patterns from the \ch{CaWO4} (magenta) and silicon (green) region taken along the [110] zone. (e) HRTEM image at the interface, showing highly crystalline silicon and \ch{CaWO4}, with an amorphous YSZ buffer in the center. Gamma correction ($\gamma=0.75$), and contrast and brightness adjustments were applied to more clearly show the \ch{CaWO4} structure.} 
    \label{STEM_CaWO4_25}
    \noindent\rule{0.48\textwidth}{1pt}
\end{figure}

\begin{figure}[htpb]
    \centering
    \includegraphics[width=0.45\textwidth]{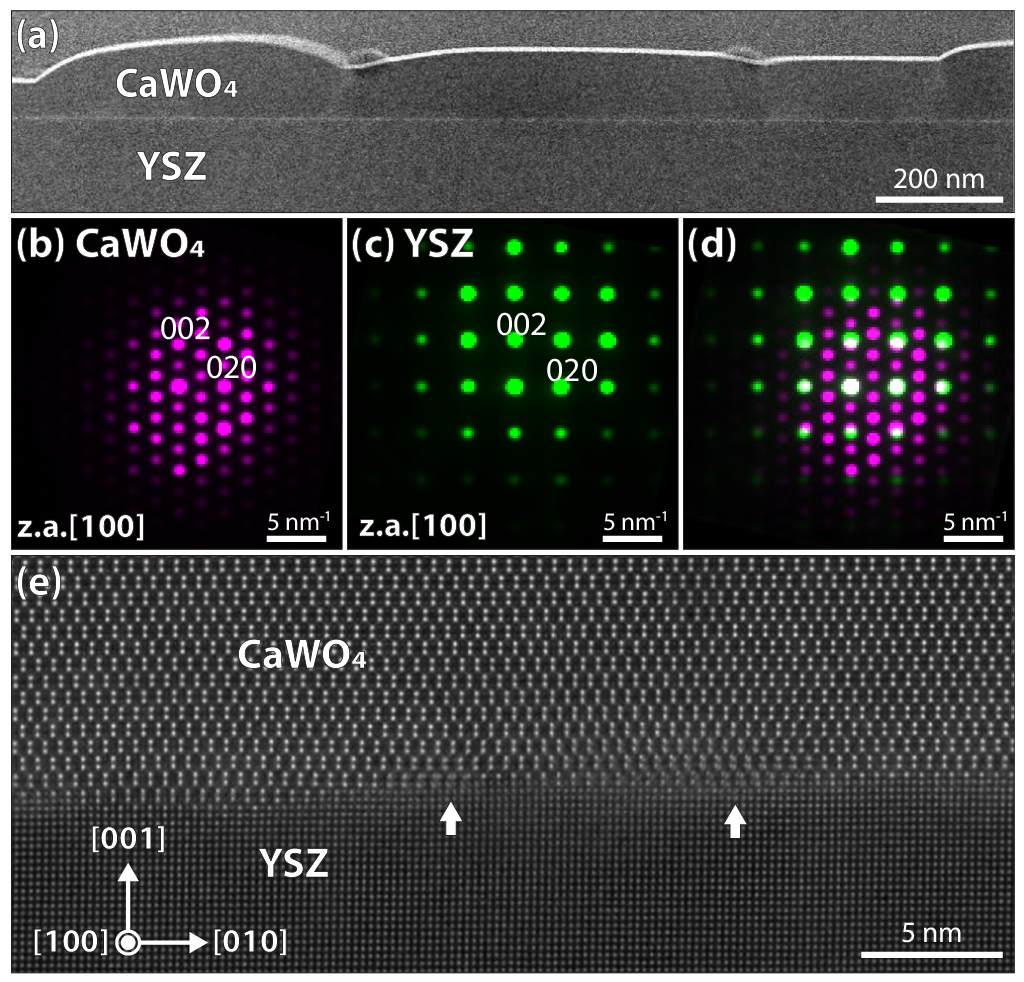}
    \caption{(a) STEM-LAADF image of heteroepitaxially grown \ch{CaWO4} on YSZ after 1000 \celsius{} 1 hour \ch{O2/Ar} anneal. (b-d) NBED patterns from the \ch{CaWO4} (magenta) and YSZ (green) region taken along the [100] zone. 
    (e) STEM-HAADF image at the atomically sharp interface between YSZ and \ch{CaWO4}. Misfit dislocations are marked by white arrows. }
    \label{STEM_CaWO4_31}
    \noindent\rule{0.48\textwidth}{1pt}
\end{figure}

A two-circle Bruker D8 Discover diffractometer is used to perform x-ray diffraction (XRD) scans and high-resolution x-ray diffraction (HRXRD) scans, which are aligned either to Si (004) reflection located at 69.135\degree{} 2$\theta$, or to the YSZ (002) reflection located at 34.835\degree{} 2$\theta$. SEM is carried out using a Zeiss Sigma 300 tool with an acceleration voltage of 10 kV.

A Thermo Fisher Helios Nanolab 600 Dualbeam focused ion beam (FIB) is used to prepare cross-sectional electron microscopy samples via lift-out processes. The sample with thin film grown on bulk YSZ is prepared along the YSZ [100] zone axis, whereas the sample with thin film grown on a YSZ buffer layer on Si is prepared along the Si [110] zone axis. 

Scanning transmission electron microscopy (STEM) annular dark field (ADF) images are acquired using an aberration-corrected Thermo Fisher Themis Z S/TEM operating at 300 kV, with a 15 pA beam current and a 25 mrad convergence semi-angle. The dwell time was 2 ${\mu}s$ and the collection angle ranges are 28-175 mrad for low angle ADF (LAADF) and 72-179 mrad for high angle ADF (HAADF) images. The HAADF image of the thin film and bulk YSZ interface was corrected for sample drift by applying the revolving STEM (RevSTEM) method \cite{SANG201428} to a 12-frame image series. Four-dimensional (4D) nanobeam electron diffraction (NBED) datasets were acquired on the same instrument using a 128 $\times$ 128-pixel Electron Microscope Pixel Array Detector (EMPAD).\cite{tate_high_2016} The convergence semi-angle was decreased to 0.46 mrad for these acquisitions. The diffraction patterns shown in the figures were averaged from thin film or substrate regions spanning approximately 1400 $\times$ 50 nm$^2$ and 650 $\times$ 50 nm$^2$ for the thin film grown on bulk YSZ and thin film grown on YSZ buffer on Si samples, respectively. 

High-resolution TEM (HRTEM) image of the YSZ buffer layer (from \ch{CaWO4}/YSZ/SOI (001) layered stack) is acquired using a Thermo Fisher Talos F200i S/TEM operating at 200 kV. The beam current was approximately 70 pA, and an objective aperture with a 10.5 mrad collection semi-angle is inserted. Drift-corrected frame integration (DCFI) in the Velox software is applied to the image, followed by gamma correction ($\gamma=0.75$) and contrast and brightness adjustments to enhance visibility of the lattice structure. 

Optical characterization is performed in a custom confocal microscopy setup designed for telecom C-band spectroscopy, wherein samples are held at 3.5 K. Time-resolved photoluminescence excitation (PLE) spectroscopy with excitation wavelengths from 1532.1 nm to 1533.3 nm (near the resonant excitation wavelength of \Er{} $Z_1\rightarrow Y_1$ in \ch{CaWO4}\cite{ourari2023}) with a step size of 0.01 nm yields inhomogeneous linewidths ($\Gamma_{\text{inh}}$) and optical lifetimes ($T_1$).  Transient spectral holeburning measurements, with detuning frequencies of 1 MHz to 1 GHz in 30 steps, yield spectral holeburning linewidths ($\Gamma_{\text{SHB}}$). The associated measurement techniques and setups are described in detail elsewhere.\cite{ji2024,grant2024}

\section{Results and Discussion}

In this study, we explore \ch{CaWO4} films grown on three different substrates: silicon (001), silicon-on-insulator (001) with $\sim$ 15 nm of epitaxially deposited YSZ, and bulk YSZ (001) substrate. Supercell layer structure schematics and in-plane lattice mismatches at room temperature are shown in Figure \ref{supercell}.

Metallic erbium was co-evaporated during the deposition of \ch{CaWO4} to perform \textit{in situ} doping of $\sim$ 30 parts per million, estimated based on extrapolation of erbium flux,~\cite{singh2020} with film thicknesses targeting 125 nm. All the samples are grown with 3 nm undoped buffer and capping layers of \ch{CaWO4}.

\subsection{\ch{CaWO4} growth on various substrates}

To establish a baseline, we first deposit \ch{CaWO4} directly on Si (001). Growth is initiated on the prepared 2$\times$1 reconstructed Si (001) surface (Fig. \ref{RHEED}(A)). Within the first nanometer, the Si streaks fade and the pattern becomes diffuse (Fig. \ref{RHEED}(B)), indicating a loss of long-range surface order consistent with an amorphous or highly disordered layer at the interface. At approximately 3 nm, faint diffraction rings emerge (Fig. \ref{RHEED}(C)), signifying the nucleation of randomly oriented polycrystalline grains. This pattern persists unchanged through the remainder of the growth (Fig. \ref{RHEED}(D)), indicating that direct deposition on Si(001) yields polycrystalline rather than epitaxial \ch{CaWO4}.

On the other hand, \ch{CaWO4} thin films deposited on bulk YSZ (001) grow epitaxially, as evident from a streaky RHEED pattern with a smooth transition from YSZ (Fig. \ref{RHEED}(E)) to \ch{CaWO4} streaks (Fig. \ref{RHEED}(F)), which happens during the first couple of nanometers of \ch{CaWO4} deposition. No intermediate diffuse or ring-like pattern is observed. The streaks remain sharp throughout the growth, with no major changes in RHEED (Fig. \ref{RHEED}(G) and (H)), indicating that the surface of the film is smooth and that there is long-range order within the film.

RHEED observations of \ch{CaWO4} growth on YSZ(001) show a smooth transition from the substrate to the film streaks, and STEM confirms that the interface is atomically sharp (Fig. \ref{STEM_CaWO4_31}). This demonstrates the feasibility of epitaxial growth of \ch{CaWO4} on YSZ(001). In contrast, similar to our findings in epitaxial \ch{CaMoO4} thin films on YSZ, \ch{CaWO4} growth quality strongly depends on the \ch{Ca}:\ch{WO3} flux ratio. If the ratio is not properly balanced, the thin film exhibits either \ch{CaO} or \ch{WO3} phases alongside the desired \ch{CaWO4} phase.

Since growth of \ch{CaWO4} on silicon yields polycrystalline films, and on YSZ (001) surfaces yields epitaxial films, we next explore a combined approach of thin epitaxial YSZ buffer layer on top of silicon (001). 

Prior to growth of the YSZ buffer layer, the SOI (001) substrate is flashed to obtain a 2$\times$1 surface reconstruction and then brought to growth temperature (Fig. \ref{RHEED}(I)). We note that this sample is an outlier in terms of Si surface quality: the integer-order streaks are spotty, indicating a rough surface, and the half-order streaks are faint, indicating only a partial 2$\times$1 reconstruction. Despite this, no discernible impact on the growth was observed. During the first nanometer of deposition, the half-order streaks slowly fade (Fig. \ref{RHEED}(J)) until only integer-order streaks remain (Fig. \ref{RHEED}(K)), indicating that the 2$\times$1 reconstruction is lifted as the surface is covered. At 2 nm of YSZ deposition, the integer-order streaks also disappear and the RHEED pattern becomes diffuse, consistent with a disordered or amorphous layer at the interface. Faint and diffuse YSZ streaks then emerge after 3 nm of growth, suggesting that YSZ crystallizes on top of this layer with limited lateral coherence. At 5 nm, the RHEED pattern ceases to evolve and remains constant for the remaining 15 nm of deposition (Fig. \ref{RHEED}(L)).

Although the YSZ exhibits a streaky RHEED pattern, indicative of epitaxial growth, \ch{CaWO4} deposited on this surface was polycrystalline (see Supplemental Information, SI). Together with the diffuse YSZ streaks, this suggests that the YSZ template lacks sufficient structural quality to promote epitaxial \ch{CaWO4} growth, possibly due to residual disorder, small domain size, or oxygen deficiency. We therefore explore high-temperature oxygen annealing as a means of improving the quality of the YSZ layer.

After YSZ deposition, the sample is transferred to an \textit{ex situ} tube furnace for a 1000 \celsius{} anneal (atmospheric pressure, oxygen/argon 20/80 mix, 1 hour). The sample is then transferred back into the MBE growth chamber, and the subsequent RHEED image (Fig. \ref{RHEED}(M)) reveals half-order streaks. We hypothesize that these likely stem from surface Zr atoms bonding together, which doubles the surface periodicity and indicates a well-ordered, reconstructed YSZ surface. Additional details of YSZ layer quality optimization can be found in the supplemental materials section.

During the deposition of \ch{CaWO4} on the annealed epitaxial YSZ layer, the half-order streaks of YSZ along the Si $\langle110\rangle$ azimuth fade within the first nanometer of growth, indicating that the YSZ surface is covered by \ch{CaWO4}. During the second nanometer, the integer-order streaks become fainter and spots develop along them, indicating surface roughening, while the streak positions remain consistent with epitaxial registry to the substrate (Fig. \ref{RHEED}(N)). As the deposition progresses (Fig. \ref{RHEED}(O)), the \ch{CaWO4} streaks become more prominent, indicating improved long-range order, though well-defined spots are still present on the integer-order streaks. Through the last 25 nm of growth, the \ch{CaWO4} streaks continue to sharpen and the spots disappear (Fig. \ref{RHEED}(P)), indicating that the growth surface has become smooth. This smoothing with increasing thickness is consistent with the coalescence of initial three-dimensional islands into a continuous film.

\begin{figure}[htpb]
    \centering
    \includegraphics[width=0.45\textwidth]{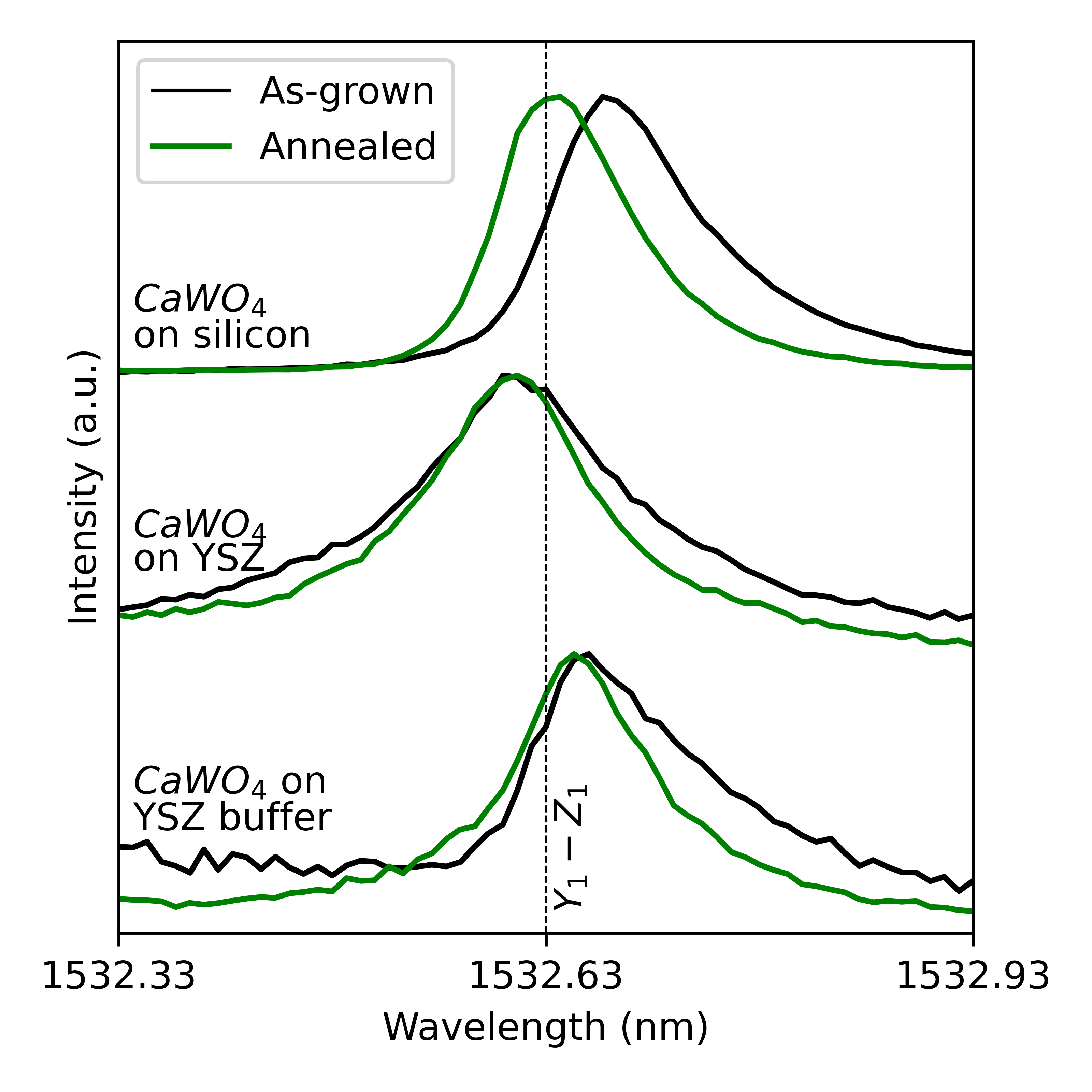}
    \caption{Narrow PLE scans across the \ch{CaWO4} $Y_1-Z_1$ transition on three different as-grown (in black) and high temperature annealed (in green) samples. The vertical black dashed line is the experimentally observed $Y_1-Z_1$ transition in ion implanted bulk \ch{CaWO4}.~\cite{ourari2023}}
    \label{PLE}
    \noindent\rule{0.48\textwidth}{1pt}
\end{figure}

\subsection{Structural comparison between samples}

To further investigate the material composition of the \ch{CaWO4} thin films grown on these three different substrates, $\theta$-2$\theta$ XRD scans from 15 to 75 \degree{} are performed on as-grown and annealed (1 hour 1000 \celsius{}, atmospheric pressure in 20\% oxygen balanced with argon) samples and are displayed in Figure \ref{1DXRD}. Black curves indicate as-grown films, while green curves are used for annealed films. 

First, the as-grown reference sample, \ch{CaWO4} grown directly on silicon, shows the expected \ch{CaWO4} reflections from a polycrystalline film, consistent with the \textit{in situ} RHEED observations. However, there are minor peaks at 33.8 and 41.9 \degree{} that cannot be ascribed to \ch{CaWO4} reflections. These peaks disappear in the annealed sample $\theta$-2$\theta$ scan, and their positions match closely to the expected positions of \ch{WO3} (-220) (33.89\degree{}) and (222) (41.86\degree{}) reflections.\cite{woodward1995} The peaks are therefore ascribed to \ch{WO3} present in the film. Similar to our previously reported studies of \ch{CaMoO4} deposition, \ch{WO3} crystallites (analogous to \ch{MoO3} crystallites for \ch{CaMoO4}) arise from non-stoichiometric deposition and then volatilize during annealing, leaving behind only the \ch{CaWO4} phase. Details of the mechanism can be found elsewhere.\cite{masiulionis2025}  

The XRD scan of as-grown \ch{CaWO4} film on bulk YSZ(001) substrate shows the expected \ch{CaWO4} (004) and (008) reflections from an epitaxial film, consistent with the RHEED observations (Fig. \ref{RHEED}(F-H)). However, peaks also arise at 23.1, 47.3, and 69.7 \degree{}, suggesting the presence of \ch{WO3} (002), (004), and ($\bar{5}12$) reflections due to the match to their expected positions (23.1, 47.3, and 69.8 \degree{} respectively).\cite{woodward1995} The \ch{WO3} reflections significantly decrease in intensity post high-temperature annealing, again suggesting evaporation of the \ch{WO3} phase. The \ch{WO3} content was also not significant enough to notice variation in RHEED patterns during growth. However, the observance of the \ch{WO3} phase suggests that the growth conditions under which \ch{CaWO4} thin film is deposited are tungsten rich.

The as-grown \ch{CaWO4} thin film deposited on the YSZ buffered SOI (001) substrate shows all of the expected peaks for an epitaxially oriented heterostructure, including YSZ (002), \ch{CaWO4} (004) and (008), and silicon (004) reflections. Additionally, there are two faint peaks at 40.5 \degree{} and 58.7 \degree{} corresponding to \ch{WO3} ($3\bar{1}1$) and ($\bar{2}24$) reflections (expected at 40.7 and 58.6 \degree{}, respectfully\cite{woodward1995}) which again disappear following annealing. 

Further analysis was carried out by HRXRD of the epitaxial \ch{CaWO4} films grown on bulk YSZ(001) and buffer YSZ/Si(001) substrates (see Figure \ref{HRXRD}). The \ch{CaWO4} (004) reflections for the as-grown films on bulk YSZ (orange) and YSZ buffer/Si(001) (blue) are 438 and 561 arcseconds, respectively. These linewidths are larger than the intrinsic thickness limited linewidth for these thin films (estimated 238 arcseconds for 125 nm film using Scherrer's equation~\cite{patterson1939}), and therefore indicate the presence of extended defects. 

Annealing improves the linewidth of the \ch{CaWO4} film grown on the buffer YSZ/Si(001) sample from 561 arcseconds down to 514 arcseconds, and for the case of \ch{CaWO4} grown on bulk YSZ sample from 438 arcseconds down to 419 arcseconds for as grown film. The peak positions of the \ch{CaWO4} reflections for the four samples (annealed/as-grown, on bulk YSZ and on buffer YSZ/Si(001)), are slightly shifted (by up to 270 arcsec) from the expected (004) reflection position (dashed line in Figure \ref{HRXRD}).\cite{blanchard1988} We believe that this observed shift arises from (and is consistent with) lattice and thermal mismatch related elastic strain. The observed shifts and our analysis on the degree of thermal mismatch strain analysis (details see SI) also suggests the film is not fully stress free at the anneal temperature. Moreover, the thermal strain is only partially transmitted to the film, leaving the dominating strain still being the lattice mismatch strain.

Cross-sectional scanning transmission electron microscopy studies were carried out to determine film and interface microstructure. Consistent with the measured \ch{CaWO4} (004) x-ray linewidths, the annealed \ch{CaWO4} thin film on YSZ buffered silicon shows a relatively high dislocation density of about $1\times10^{10}$ cm$^{-2}$ as seen in the The STEM-LAADF cross-sectional image (Figure \ref{STEM_CaWO4_25} a)). 4D-STEM NBED patterns averaged from the thin film and substrate region suggests the growth of \ch{CaWO4} is single crystalline in the imaged area and reveal an epitaxial relationship of \ch{CaWO4}(001)||Si(001) and \ch{CaWO4}[110]||Si[110]. The \ch{CaWO4}/YSZ/Si interface is examined by HRTEM, where the absence of atomic-column contrast in the YSZ layer suggests an amorphous structure, which contradicts the RHEED observation of streaks during YSZ growth and before initialization of \ch{CaWO4} growth. Despite the amorphous YSZ buffer layer, \ch{CaWO4} grows as a single-crystalline film and maintains epitaxial registry with the underlying Si substrate, in turn suggesting that the YSZ buffer layer has become amorphous either during the \ch{CaWO4} deposition or during high temperature oxygen anneal post deposition of \ch{CaWO4}.

On the other hand, the annealed \ch{CaWO4} thin film grown on YSZ substrate displays a lower defect density, as shown in Figure \ref{STEM_CaWO4_31} (a), without any threading dislocations visible in the area surveyed (for a threading dislocation density of less than $8\times10^8$ cm$^{-2}$). The vertical lines in the film are grain boundaries between \ch{CaWO4} crystallites that coalesced during annealing. (as can be seen in the plane-view SEM in SI figure 2). 4D-STEM NBED patterns averaged from the \ch{CaWO4} thin film and YSZ substrate region reveal high crystallinity throughout the thin film and a well-resolved epitaxial relationship of \ch{CaWO4}(001)||YSZ(001) and \ch{CaWO4}[100]||YSZ[100]. The STEM-HAADF image of the \ch{CaWO4}/YSZ interface shows an atomically sharp interface with steps not exceeding two \ch{CaWO4} unit cells in height. Interfacial misfit dislocations are clearly visible (note the two marked by arrows in the figure) to accommodate the lattice mismatch of $-2.3\%$. 

\subsection{Optical properties and comparison}

Next we explore the optical properties of erbium doped into the \ch{CaWO4} thin films, as that can provide insight on the quality of the grown films plus information on the potential of such integrated structures for quantum network applications. Figure~\ref{PLE} shows narrow-range PLE scans performed over the $^4I_{13/2} \rightarrow ^4I_{15/2}$ $Y_1-Z_1$ transition of erbium in \ch{CaWO4} thin films. Observing the as-grown samples (black curves in Fig.~\ref{PLE}), the emission peak of all three samples is shifted from the experimentally accepted value of 1532.63~nm observed in ion-implanted \Er{}:\ch{CaWO4} bulk crystal.\cite{ourari2023} We attribute these shifts to growth-induced strain, arising predominantly from the combination of lattice mismatch and thermal expansion mismatch from cooling after growth. 

For the epitaxial \ch{CaWO4} film grown on the YSZ substrate, the lattice mismatch of $-2.3$~\% is expected to produce compressive in-plane strain. However, the residual in-plane strain inferred from the \ch{CaWO4} (004) reflection\cite{blanchard1988} ($\nu = 0.29$\cite{zheng2024}) is $-0.10$~\%, far smaller than the coherent misfit, which indicates that the film as grown is almost fully relaxed. The PLE data, on the other hand, indicates presence of compressive strain in the film with a blue-shifted $Y_1-Z_1$ transition \cite{hammer2025}. 

For the two samples grown on silicon, the polycrystalline film grown directly on Si (001) and the epitaxial film grown on the 15~nm YSZ buffer, tensile in-plane strain is expected (a lattice mismatch of up to $+3.5$~\%), and the $Y_1$--$Z_1$ transitions should be redshifted in both cases. The observed tensile strain from HRXRD (Fig. \ref{HRXRD}, strain analysis see SI) and the red-shifted $Y_1-Z_1$ transition are consistent with each other. 

Assuming full relaxation of the \ch{CaWO4} thin film to the substrate at 1000~\celsius{}, thermal expansion mismatch should impart additional in-plane tensile strain to all three films upon cooling. From our strain analysis (see SI), cooling to room temperature introduces additional tensile strain of 0.34~\% on YSZ and 0.92~\% on silicon. The HRXRD results suggests that only a fraction of the thermal tensile strain is retained by the film (see SI). After annealing, the $Y_1$--$Z_1$ peak of the \ch{CaWO4}/YSZ film redshifts by 0.01~nm, as expected for added tensile in-plane strain, while that of the \ch{CaWO4}/YSZ/Si film blueshifts by 0.01~nm, contrary to this expectation. Since both shifts are within the measurement uncertainty ($\pm$0.01~nm), we do not consider the opposite sign in the \ch{CaWO4}/YSZ/Si film to be significant. In contrast, the $Y_1$--$Z_1$ peak of the polycrystalline film grown directly on silicon shifts to the bulk value of 1532.63~nm, which we attribute to complete relaxation of the growth-induced strain and to the formation of small, randomly oriented crystallites observed by SEM (see SI).

All three samples show a reduction in $\Gamma_{\text{inh}}$ of 16-24\%{} and an increase in $T_1$ of 7-58\%{} after the high-temperature anneal (Table~\ref{Optical}). The narrower $\Gamma_{\text{inh}}$ suggests a more homogeneous local environment around the \Er{} ions, while the longer $T_1$ suggests suppression of non-radiative relaxation pathways. Both effects are likely due to a reduced oxygen vacancy density in the annealed films compared to the as-grown films.

\begin{table*}[htpb]
    \centering
    \begin{tabular*}{\textwidth}{@{\extracolsep{\fill}}|c||c|c||c|c||c|c||c|c|}
        \hline
        Sample & 
        \multicolumn{2}{c||}{$Y_1-Z_1$ location (nm)} & 
        \multicolumn{2}{c||}{$Y_1-Z_1$ $\Gamma_{\text{inh}}$ (GHz)} & 
        \multicolumn{2}{c||}{$Y_1-Z_1$ $T_1$ (ms)} & 
        \multicolumn{2}{c|}{$Y_1-Z_1$ $\Gamma_{\text{SHB}}$ (MHz)}\\ 
        \hline
        & As-grown & Annealed & As-grown & Annealed & As-grown & Annealed & As-grown & Annealed\\ \hline
        \ch{CaWO4} on Si         & 1532.67(1) & 1532.64(1) & 14.8(4)  & 12.5(4)  & 3.3(1)   & 5.2(4)   & 11(1)    & 37(4)\\    \hline
        \ch{CaWO4} on bulk YSZ   & 1532.60(1)  & 1532.61(1)  & 23.4(6)  & 18.7(3)  & 2.9(2)   & 3.1(3)   & 34(11)   & 12(2)\\    \hline
        \ch{CaWO4} on YSZ buffer & 1532.66(1)  & 1532.65(1)  & 20(1)    & 15.3(3)  & 3.5(7)   & 4.0(6)   & 75(7)    & 38(2)\\    \hline
    \end{tabular*}
    \caption{A summary of optical properties of three \ch{CaWO4} thin films grown on different substrates.}
    \label{Optical}
\end{table*}

In contrast to the inhomogeneous linewidth, the transient spectral hole burning linewidth $\Gamma_{\text{SHB}}$ does not respond consistently to annealing (Table~\ref{Optical}). $\Gamma_{\text{SHB}}$ increases by 236\% after annealing for \ch{CaWO4} on silicon, but decreases by 65\% and 49\% for \ch{CaWO4} on bulk YSZ and on YSZ-buffered silicon, respectively. A similar post-anneal increase in $\Gamma_{\text{SHB}}$ was reported for erbium-doped \ch{CeO2} on silicon under comparable annealing conditions~\cite{grant2024}. Given the substrate dependence observed in this study, we suspect that annealing in the absence of a YSZ layer oxidizes the silicon interface, introducing new defects and altering oxygen vacancy and charge-compensation defects in the \ch{CaWO4} film~\cite{somjit2026}. The resulting electromagnetic noise could couple to \Er{} ions and add decoherence channels. Consistent with this picture, STEM shows no evidence of interfacial oxidation for films on YSZ, even after the 1000~\celsius{} anneal (Figs.~\ref{STEM_CaWO4_25} and~\ref{STEM_CaWO4_31}). The underlying mechanism controlling $\Gamma_{\text{SHB}}$ as a function of annealing upon different substrates remains under investigation.

\section{Conclusion}

This study demonstrates that heteroepitaxial integration of \ch{CaWO4} on silicon (001) using MBE and e-beam deposition methods can be enabled via the use of a thin epitaxial buffer layer of YSZ, extending the utility of this material system to include established silicon fabrication techniques for silicon-based photonic and electronic device applications. Epitaxial integration also establishes a well-defined crystallographic orientation of the host crystal, enabling precise alignment of external applied magnetic fields relative to the highly anisotropic g-factor, and consequently, precise control of the erbium spin. With the introduction of the thin YSZ layer, the optical properties of 30 ppm erbium doped \ch{CaWO4} 125 nm thick thin films are comparable to those of samples grown epitaxially on bulk YSZ. We also observe \Er{} $Y_1-Z_1$ energy level shifting with varying substrate-induced strain, with compressive out-of-plane strain resulting in a redshift and tensile out-of-plane strain resulting in a blueshift.

\begin{acknowledgments}

This material is based upon work supported by the Air Force Office of Scientific Research under award number FA9550-24-1-0266. Part of this work was supported by advanced materials manufacturing technologies office and by Q-NEXT, a U.S. Department of Energy Office of Science National Quantum Information Science Research Centers under Award No. DE-FOA-0002253. Work performed at the Center for Nanoscale Materials, a U.S. Department of Energy Office of Science User Facility, was supported by the U.S. DOE, Office of Basic Energy Sciences, under Contract No. DE-AC02-06CH11357. Work at MIT was carried out using the facilities at MIT.nano and supported by the AFOSR through grant No. FA9550-23-1-0667.

\end{acknowledgments}

\section{Author Declarations}

\subsection*{Competing interests:}

All authors declare they have no competing interests.

\subsection*{Author Contributions}

I.M. and S.G. conceived of and designed the experiments. I.M., Y.Z., J.G., and D.B carried out sample growths. B.Y.X.L. and J.M.L. carried out STEM characterization. I.M. carried out XRD and optical measurements. I.M. and C.M. carried SEM characterization. C.M. carried out AFM measurements. I.M. and S.G. led the manuscript writing with editorial advice from G.D.G. and J.Z. Overall interpretation and analysis of the results were led by I.M. and S.G. All authors contributed to the manuscript.

\textbf{Ignas Masiulionis}: Conceptualization (lead); Data curation (lead); Formal analysis (equal); Investigation (lead); Methodology (lead); Visualization (lead); Writing – original draft (equal); Writing – review \& editing (equal). \textbf{Bonnie Y.X. Lin}: Data curation (supporting); Investigation (supporting); Investigation (equal); Writing – original draft (equal); Writing – review \& editing (supporting). \textbf{Yizhi Zhao}: Data curation (supporting), Investigation (supporting), Methodology (supporting). \textbf{Debaleen Biswas}: Data curation (supporting), Investigation (supporting), Methodology (supporting). \textbf{Claire McDermott}: Data curation (supporting), Investigation (supporting). \textbf{Jialun Ge}: Investigation (supporting). \textbf{Gregory D. Grant}: Data curation (supporting), Methodology (supporting), Visualization (equal); Writing – original draft (equal); Writing – review \& editing (equal). \textbf{Jiefei Zhang}: Methodology (supporting); Writing – original draft (equal); Writing – review \& editing (equal). \textbf{James M. LeBeau}: Formal analysis (supporting); Funding acquisition (equal); Investigation (supporting);  Resources (equal); Supervision (equal); Visualization - (supporting); Writing – original draft (supporting); Writing – review \& editing (supporting). \textbf{David D. Awschalom}: Funding acquisition (equal); Resources (equal). \textbf{Supratik Guha}: Conceptualization (supporting); Formal analysis (equal); Funding acquisition (equal); Methodology (supporting); Resources (equal); Supervision (equal); Writing – original draft (equal); Writing – review \& editing (equal).

\section*{Data Availability Statement}

The data that support the findings of this study are available from the corresponding author upon reasonable request.

\bibliography{aipsamp_v2}

@article{grant2024,
    author = {Grant, Gregory D. and Zhang, Jiefei and Masiulionis, Ignas and Chattaraj, Swarnabha and Sautter, Kathryn E. and Sullivan, Sean E. and Chebrolu, Rishi and Liu, Yuzi and Martins, Jessica B. and Niklas, Jens and Dibos, Alan M. and Kewalramani, Sumit and Freeland, John W. and Wen, Jianguo and Poluektov, Oleg G. and Heremans, F. Joseph and Awschalom, David D. and Guha, Supratik},
    title = {Optical and microstructural characterization of {Er$^{3+}$} doped epitaxial cerium oxide on silicon},
    journal = {APL Materials},
    volume = {12},
    number = {2},
    pages = {021121},
    year = {2024},
    month = {02},
    issn = {2166-532X},
    doi = {10.1063/5.0181717},
    url = {https://doi.org/10.1063/5.0181717},
}

@article{gerasimov2024,
title = {Magneto-optical and high-frequency electron paramagnetic resonance spectroscopy of {Er$^{3+}$} ions in {CaMoO$_4$} single crystal},
journal = {Journal of Luminescence},
volume = {270},
pages = {120564},
year = {2024},
issn = {0022-2313},
doi = {https://doi.org/10.1016/j.jlumin.2024.120564},
url = {https://www.sciencedirect.com/science/article/pii/S0022231324001285},
author = {K.I. Gerasimov and E.I. Baibekov and M.M. Minnegaliev and G.S. Shakurov and R.B. Zaripov and S.A. Moiseev and A.V. Lebedev and B.Z. Malkin},
}

@article{dibos2022,
  title={Purcell enhancement of erbium ions in {TiO$_2$} on silicon nanocavities},
  author={Dibos, Alan M and Solomon, Michael T and Sullivan, Sean E and Singh, Manish K and Sautter, Kathryn E and Horn, Connor P and Grant, Gregory D and Lin, Yulin and Wen, Jianguo and Heremans, F Joseph and others},
  journal={Nano Letters},
  volume={22},
  number={16},
  pages={6530--6536},
  year={2022},
  publisher={ACS Publications}
}

@article{ji2024,
  title={Nanocavity-mediated {Purcell} enhancement of {Er} in {TiO$_2$} thin films grown via atomic layer deposition},
  author={Ji, Cheng and Solomon, Michael T and Grant, Gregory D and Tanaka, Koichi and Hua, Muchuan and Wen, Jianguo and Seth, Sagar Kumar and Horn, Connor P and Masiulionis, Ignas and Singh, Manish Kumar and others},
  journal={ACS nano},
  volume={18},
  number={14},
  pages={9929--9941},
  year={2024},
  publisher={ACS Publications}
}

@article{singh2020,
  title={Epitaxial {Er}-doped {Y$_2$O$_3$} on silicon for quantum coherent devices},
  author={Singh, Manish Kumar and Prakash, Abhinav and Wolfowicz, Gary and Wen, Jianguo and Huang, Yizhong and Rajh, Tijana and Awschalom, David D and Zhong, Tian and Guha, Supratik},
  journal={APL Materials},
  volume={8},
  number={3},
  year={2020},
  publisher={AIP Publishing}
}

@article{horvath2023,
  title={Strong {Purcell} enhancement of an optical magnetic dipole transition},
  author={Horvath, Sebastian P and Phenicie, Christopher M and Ourari, Salim and Uysal, Mehmet T and Chen, Songtao and Dusanowski, {\L}ukasz and Raha, Mouktik and Stevenson, Paul and Turflinger, Adam T and Cava, Robert J and others},
  journal={arXiv preprint arXiv:2307.03022},
  year={2023}
}

@article{le2021,
  title={Twenty-three--millisecond electron spin coherence of erbium ions in a natural-abundance crystal},
  author={Le Dantec, Marianne and Ran{\v{c}}i{\'c}, Milo{\v{s}} and Lin, Sen and Billaud, Eric and Ranjan, Vishal and Flanigan, Daniel and Bertaina, Sylvain and Chaneli{\`e}re, Thierry and Goldner, Philippe and Erb, Andreas and others},
  journal={Science advances},
  volume={7},
  number={51},
  pages={eabj9786},
  year={2021},
  publisher={American Association for the Advancement of Science}
}

@article{ourari2023,
  title={Indistinguishable telecom band photons from a single {Er} ion in the solid state},
  author={Ourari, Salim and Dusanowski, {\L}ukasz and Horvath, Sebastian P and Uysal, Mehmet T and Phenicie, Christopher M and Stevenson, Paul and Raha, Mouktik and Chen, Songtao and Cava, Robert J and de Leon, Nathalie P and others},
  journal={Nature},
  volume={620},
  number={7976},
  pages={977--981},
  year={2023},
  publisher={Nature Publishing Group UK London}
}

@article{bachelet2011,
    author = {Bachelet, R. and de Coux, P. and Warot-Fonrose, B. and Skumryev, V. and Fontcuberta, J. and Sánchez, F.},
    title = {{CoFe$_2$O$_4$}/buffer layer ultrathin heterostructures on {Si}(001)},
    journal = {Journal of Applied Physics},
    volume = {110},
    number = {8},
    pages = {086102},
    year = {2011},
    month = {10},
    issn = {0021-8979},
}

@article{wang2000,
    year = {2000},
    month = {aug},
    publisher = {},
    volume = {15},
    number = {8},
    pages = {836},
    author = {S J Wang and C K Ong and L P You and S Y Xu},
    title = {Epitaxial growth of yittria-stabilized zirconia oxide thin
    film on natively oxidized silicon wafer without an amorphous
    layer},
    journal = {Semiconductor Science and Technology},
}

@phdthesis{dubbink2017,
    title = "Epitaxial oxides on silicon by pulsed laser deposition",
    author = "D. Dubbink",
    year = "2017",
    isbn = "978-90-365-4421-4",
    publisher = "University of Twente",
    school = "University of Twente",
}

@article{bardal1994,
    author = {Bardal, A. and Matthée, Th. and Wecker, J. and Samwer, K.},
    title = {Initial stages of epitaxial growth of {Y}‐stabilized {ZrO$_2$} thin films on a‐{SiO$_x$}/{Si}(001) substrates},
    journal = {Journal of Applied Physics},
    volume = {75},
    number = {6},
    pages = {2902-2910},
    year = {1994},
    month = {03},
    issn = {0021-8979},
}

@article{fukumoto1988,
year = {1988},
publisher = {Japan Journal of Applied Physics},
volume = {27},
number = {8A},
pages = {L1404},
author = {Fukumoto, Hirofumi and Imura, Takeshi and Osaka, Yukio},
title = {Heteroepitaxial Growth of Yttria-Stabilized Zirconia ({YSZ}) on Silicon},
journal = {Japanese Journal of Applied Physics},
}

@article{masiulionis2025,
    author = {Masiulionis, Ignas and Lin, Bonnie Y. X. and Seth, Sagar Kumar and Grant, Gregory D. and Lindquist, Wanda L. and Kim, Sungjoon and Kim, Junghwa and Yanguas-Gil, Angel and Elam, Jeffrey W. and Zhang, Jiefei and LeBeau, James M. and Awschalom, David D. and Guha, Supratik},
    title = {Microstructural and preliminary optical and microwave characterization of erbium-doped {CaMoO$_4$} thin films},
    journal = {APL Materials},
    volume = {13},
    number = {10},
    pages = {101116},
    year = {2025},
    month = {10},
    issn = {2166-532X},
}

@book{reinhardt2018,
  title={Handbook of silicon wafer cleaning technology},
  author={Reinhardt, Karen and Kern, Werner},
  year={2018},
  publisher={William Andrew}
}

@article{kanai2022,
author = {Shun Kanai  and F. Joseph Heremans  and Hosung Seo  and Gary Wolfowicz  and Christopher P. Anderson  and Sean E. Sullivan  and Mykyta Onizhuk  and Giulia Galli  and David D. Awschalom  and Hideo Ohno },
title = {Generalized scaling of spin qubit coherence in over 12,000 host materials},
journal = {Proceedings of the National Academy of Sciences},
volume = {119},
number = {15},
pages = {e2121808119},
year = {2022},
}

@article{tang2026,
title={Isotopically enriched epitaxial {CaWO$_{4}$} thin films for {Er$^{3+}$} spin-photon quantum interfaces}, 
author={Hanlin Tang and Kidae Shin and Ashwin K. Boddeti and Sebastian P. Horvath and Adam Turflinger and Joseph Alexander and Jeffrey A. Dhas and Zihua Zhu and Shuhang Pan and Jeff D. Thompson and Yingge Du and Frederick J. Walker and Charles H. Ahn},
year={2026},
primaryClass={quant-ph},
url={https://arxiv.org/abs/2604.24582}, 
journal={arXiv preprint arXiv:2604.24582},
}

@article{phenicie2019,
author = {Phenicie, Christopher M. and Stevenson, Paul and Welinski, Sacha and Rose, Brendon C. and Asfaw, Abraham T. and Cava, Robert J. and Lyon, Stephen A. and de Leon, Nathalie P. and Thompson, Jeff D.},
title = {Narrow Optical Line Widths in Erbium Implanted in {TiO$_2$}},
journal = {Nano Letters},
volume = {19},
number = {12},
pages = {8928-8933},
year = {2019},
doi = {10.1021/acs.nanolett.9b03831},
note ={PMID: 31765161},
URL = {https://doi.org/10.1021/acs.nanolett.9b03831},
}

@article{xie2021,
  title = {Characterization of {Er$^{3+}$}:{YVO$_{4}$} for microwave to optical transduction},
  author = {Xie, Tian and Rochman, Jake and Bartholomew, John G. and Ruskuc, Andrei and Kindem, Jonathan M. and Craiciu, Ioana and Thiel, Charles W. and Cone, Rufus L. and Faraon, Andrei},
  journal = {Phys. Rev. B},
  volume = {104},
  issue = {5},
  pages = {054111},
  numpages = {10},
  year = {2021},
  month = {Aug},
  publisher = {American Physical Society},
  doi = {10.1103/PhysRevB.104.054111},
  url = {https://link.aps.org/doi/10.1103/PhysRevB.104.054111}
}

@article{rancic2022,
  title = {Electron-spin spectral diffusion in an erbium doped crystal at millikelvin temperatures},
  author = {Ran\ifmmode \check{c}\else \v{c}\fi{}i\ifmmode \acute{c}\else \'{c}\fi{}, M. and Le Dantec, M. and Lin, S. and Bertaina, S. and Chaneli\`ere, T. and Serrano, D. and Goldner, P. and Liu, R. B. and Flurin, E. and Est\`eve, D. and Vion, D. and Bertet, P.},
  journal = {Phys. Rev. B},
  volume = {106},
  issue = {14},
  pages = {144412},
  numpages = {10},
  year = {2022},
  month = {Oct},
  publisher = {American Physical Society},
  doi = {10.1103/PhysRevB.106.144412},
  url = {https://link.aps.org/doi/10.1103/PhysRevB.106.144412}
}

@article{tang2024,
    author = {Tang, Hanlin and Shin, Kidae and Pan, Shuhang and Li, Hanshi and Walker, Frederick J. and Ahn, Charles H.},
    title = {Homoepitaxial growth of {CaWO$_4$}},
    journal = {Journal of Vacuum Science \&{} Technology A},
    volume = {42},
    number = {2},
    pages = {022701},
    year = {2024},
    month = {01},
    issn = {0734-2101},
    doi = {10.1116/6.0003181},
    url = {https://doi.org/10.1116/6.0003181},
}

@article{hubbard1996,
  title={Thermodynamic stability of binary oxides in contact with silicon},
  author={Hubbard, KJ and Schlom, DG},
  journal={Journal of Materials Research},
  volume={11},
  number={11},
  pages={2757--2776},
  year={1996},
  publisher={Cambridge University Press}
}

@article{mckee1991,
    author = {McKee, R. A. and Walker, F. J. and Conner, J. R. and Specht, E. D. and Zelmon, D. E.},
    title = {Molecular beam epitaxy growth of epitaxial barium silicide, barium oxide, and barium titanate on silicon},
    journal = {Applied Physics Letters},
    volume = {59},
    number = {7},
    pages = {782-784},
    year = {1991},
    month = {08},
    issn = {0003-6951},
    doi = {10.1063/1.105341},
    url = {https://doi.org/10.1063/1.105341},
}

@article{yu2000,
    author = {Yu, Z. and Ramdani, J. and Curless, J. A. and Overgaard, C. D. and Finder, J. M. and Droopad, R. and Eisenbeiser, K. W. and Hallmark, J. A. and Ooms, W. J. and Kaushik, V. S.},
    title = {Epitaxial oxide thin films on {Si}(001)},
    journal = {Journal of Vacuum Science \&{} Technology B: Microelectronics and Nanometer Structures Processing, Measurement, and Phenomena},
    volume = {18},
    number = {4},
    pages = {2139-2145},
    year = {2000},
    month = {07},
    issn = {1071-1023},
    doi = {10.1116/1.1303737},
    url = {https://doi.org/10.1116/1.1303737},
}

@article{tate_high_2016,
  title={High dynamic range pixel array detector for scanning transmission electron microscopy},
  author={Tate, Mark W and Purohit, Prafull and Chamberlain, Darol and Nguyen, Kayla X and Hovden, Robert and Chang, Celesta S and Deb, Pratiti and Turgut, Emrah and Heron, John T and Schlom, Darrell G and others},
  journal={Microscopy and Microanalysis},
  volume={22},
  number={1},
  pages={237--249},
  year={2016},
  publisher={Oxford University Press}
}

@article{SANG201428,
title = {Revolving scanning transmission electron microscopy: Correcting sample drift distortion without prior knowledge},
journal = {Ultramicroscopy},
volume = {138},
pages = {28-35},
year = {2014},
issn = {0304-3991},
doi = {https://doi.org/10.1016/j.ultramic.2013.12.004},
url = {https://www.sciencedirect.com/science/article/pii/S0304399113003161},
author = {Xiahan Sang and James M. LeBeau},
}

@article{hartman2026,
  title={Dielectric properties of single-crystal calcium tungstate},
  author={Hartman, Elrina and Tobar, Michael E and McAllister, Ben T and Bourhill, Jeremy and Erb, Andreas and Goryachev, Maxim},
  journal={Physical Review Applied},
  volume={25},
  number={3},
  pages={034055},
  year={2026},
  publisher={APS}
}

@article{woodward1995,
title = {Structure refinement of triclinic tungsten trioxide},
journal = {Journal of Physics and Chemistry of Solids},
volume = {56},
number = {10},
pages = {1305-1315},
year = {1995},
issn = {0022-3697},
doi = {https://doi.org/10.1016/0022-3697(95)00063-1},
url = {https://www.sciencedirect.com/science/article/pii/0022369795000631},
author = {P.M. Woodward and A.W. Sleight and T. Vogt},
}

@misc{blanchard1988,
  author       = {Blanchard, F.},
  title        = {X-ray Powder Diffraction Data},
  howpublished = {Department of Geology, University of Florida, ICDD Grant-in-Aid},
  year         = {1988},
  note         = {International Centre for Diffraction Data (ICDD) Powder Diffraction File entry}
}

@misc{hammer2025,
      title={Quantum Coherence of Rare-Earth Ions in Heterogeneous Photonic Interfaces}, 
      author={Henry C. Hammer and Hassan A. Bukhari and Yogendra Limbu and Brett M. Wasick and Christopher Rouleau and Michael E. Flatté and Durga Paudyal and Denis R. Candido and Ravitej Uppu},
      year={2025},
      eprint={2511.19668},
      archivePrefix={arXiv},
      primaryClass={quant-ph},
      url={https://arxiv.org/abs/2511.19668}, 
}

@misc{somjit2026,
      title={Optical decoherence in {Er$^{3+}$}-doped {CeO$_2$} spin qubit platforms}, 
      author={Vrindaa Somjit and Ignas Masiulionis and Gregory D. Grant and Weiguo Jing and Matteo Giantomassi and Supratik Guha and Gian-Marco Rignanese and F. Joseph Heremans and Jiefei Zhang and Giulia Galli},
      year={2026},
      eprint={2608.17867},
      archivePrefix={arXiv},
      primaryClass={cond-mat.mtrl-sci},
      url={https://arxiv.org/abs/2608.17867}, 
}

@article{zheng2024,
  title={Computational and experimental investigations on structural, electronic and optical properties of scheelite compounds},
  author={Zheng, Xingke and Du, Aochen and Ye, Yun and Chen, Enguo and Xu, Sheng and Guo, Tailiang},
  journal={Physica Scripta},
  volume={99},
  number={7},
  pages={075913},
  year={2024},
  publisher={IOP Publishing}
}

@article{seth2026,
    author = {Seth, Sagar Kumar and Lin, Bonnie Y. X. and Masiulionis, Ignas and Grant, Gregory D. and McDermott, Claire M. and Heremans, F. Joseph and Zhang, Jiefei and LeBeau, James M. and Awschalom, David D. and Guha, Supratik},
    title = {Microstructural and optical characterization of Erbium-doped calcium tungstate films on yttria-stabilized zirconia},
    journal = {Journal of Vacuum Science \&{} Technology A},
    volume = {44},
    number = {6},
    pages = {062702},
    year = {2026},
    month = {10},
    issn = {0734-2101},
    doi = {10.1116/6.0005722},
    url = {https://doi.org/10.1116/6.0005722},
}

@article{Momma2011,
    author = "Momma, Koichi and Izumi, Fujio",
    title = "{{\textsc{Vesta}3} for three-dimensional visualization of crystal, volumetric and morphology data}",
    journal = "Journal of Applied Crystallography",
    year = "2011",
    volume = "44",
    number = "6",
    pages = "1272--1276",
    month = "Dec",
    doi = {10.1107/S0021889811038970},
    url = {https://doi.org/10.1107/S0021889811038970},
}

@article{patterson1939,
  title = {The {Scherrer} Formula for X-Ray Particle Size Determination},
  author = {Patterson, A. L.},
  journal = {Phys. Rev.},
  volume = {56},
  issue = {10},
  pages = {978--982},
  numpages = {0},
  year = {1939},
  month = {Nov},
  publisher = {American Physical Society},
  doi = {10.1103/PhysRev.56.978},
  url = {https://link.aps.org/doi/10.1103/PhysRev.56.978}
}

\end{document}